\IfFileExists{colortbl.sty}{\PassOptionsToPackage{table}{xcolor}}{}
\documentclass{amii}

\setcitestyle{numbers,square,comma}
\usepackage{tabularx}
\usepackage{array}
\usepackage{placeins}
\usepackage{enumitem}
\usepackage{orcidlink}
\setlist[itemize]{leftmargin=10pt}

\newcolumntype{Y}{>{\raggedright\arraybackslash}X}
\newcommand{\fault}[1]{\texttt{\detokenize{#1}}}

\definecolor{keyboxframe}{RGB}{38,70,110}
\definecolor{keyboxback}{RGB}{241,245,249}
\newcommand{\fdbox}[1]{%
\par\medskip\noindent
\begin{tcolorbox}[enhanced, sharp corners, colback=keyboxback, colframe=keyboxback,
  boxrule=0pt, left=8pt, right=8pt, top=4pt, bottom=4pt,
  borderline west={2.5pt}{0pt}{keyboxframe}]
#1
\end{tcolorbox}
\par\medskip}

\patchcmd{\title}{\huge}{\LARGE}{}{\PackageError{amii-preprint}{Could not set title size}{Check the Amii class title definition.}}
\title{MIF-Diag: LLM-based metric--log fusion for metrics-insufficient fault diagnosis in big-data platforms}
\author[1]{Xuewei Chen}{0009-0003-0430-3885}
\author[2]{Gou Tan}{0009-0008-6580-1470}
\author[1,\dagger]{Pengfei Chen}{0000-0003-0972-6900}

\affiliation[1]{School of Computer Science and Engineering, Sun Yat-sen University, Guangzhou 510006, China}
\affiliation[2]{School of Systems Science and Engineering, Sun Yat-sen University, Guangzhou 510275, China}

\contribution[\dagger]{Corresponding author}
\authornote{\textbf{E-mail:} \email{chenxw86@mail2.sysu.edu.cn}; \email{tang29@mail2.sysu.edu.cn}; \email{chenpf7@mail.sysu.edu.cn}}
\shorttitle{MIF-Diag for fault type diagnosis}
\shortauthors{X. Chen et al.}
\metadata[Keywords]{Fault diagnosis, Big-data platforms, Multimodal learning, Metrics-insufficient faults, Large language models}

\abstract{
Fault diagnosis is important for timely recovery in big-data platforms. Existing multimodal methods combine metrics and logs for fault diagnosis. However, metrics collected within a monitoring window can provide limited information for distinguishing fault types. Existing studies mainly examine the effect of removing metrics and provide limited evidence about fault diagnosis under this condition.
We define such cases as metrics-insufficient faults (MIFs) and construct HadoopMIF to evaluate fault diagnosis under this condition. HadoopMIF pairs metrics and logs from the same monitoring window and records collection groups for evaluation. We propose MIF-Diag to combine diagnostic information from logs with complementary information from metrics. We extract features from both sources and use feature tokenization to convert them into a fixed-length sequence of embeddings for a pretrained large language model. We train DoRA adapters for fault detection and transfer the learned parameters to initialize fault classification.
In group cross-validation on HadoopMIF, metrics alone yield a mean Cause Macro-F1 of 41.89\%. Joint inputs achieve 89.72\%, an improvement of 11.49 percentage points over logs alone. With fault detection decisions fixed, adapter transfer improves Cause Macro-F1 by 1.30 percentage points over direct fault classification training. After separate training on public Spark data, the fault detection model achieves 87.77\% mean binary Macro-F1.
}

\begin{document}
\maketitle

\section{Introduction}
\label{sec:introduction}

Big-data platforms are widely used to process large-scale computing jobs, and failures can disrupt business operations. For example, in 2025, a compute resource allocation failure in Microsoft Azure Synapse caused some Spark jobs to fail, with an impact window of nearly eight hours \citep{microsoft2025azureallocator}. Different fault types require different corrective actions \citep{rabkin2013hadoop}. Accurate fault diagnosis is therefore important for timely recovery. Existing multimodal methods combine monitoring data such as metrics and logs to improve anomaly detection and fault diagnosis \citep{zasadzinski2018noops,lee2023hades,Tan2026LLMRCA,Huang2026OpsLens,Liang2026MetaRCA,Ye2026ProfRCA}.

However, existing studies on multimodal fault diagnosis still face the following limitations.
(1) \textit{Limited evaluation.} Ablation studies show that removing metrics can substantially reduce the performance of some multimodal methods \citep{lee2023hades}. This suggests that these methods can be sensitive to metrics. However, even when metrics are available, they may not provide enough information to distinguish fault types \citep{lee2023hades}. Existing ablation studies mainly examine the effect of removing metrics. They provide limited evidence about fault diagnosis when metrics are available but contain insufficient information for distinguishing fault types.
(2) \textit{Limited use of complementary information.} Existing methods mainly use feature fusion to learn joint representations of metrics and logs \citep{zasadzinski2018noops,lee2023hades}. However, these monitoring sources can provide different amounts of information for distinguishing fault types. When metrics provide limited information, how to make better use of diagnostic information from logs while retaining useful information from metrics remains an open question.
We therefore investigate the following question: \textbf{How can we accurately diagnose faults by combining metrics and logs when metrics are insufficient?}

\begin{figure*}[t]
\centering
\includegraphics[width=\textwidth]{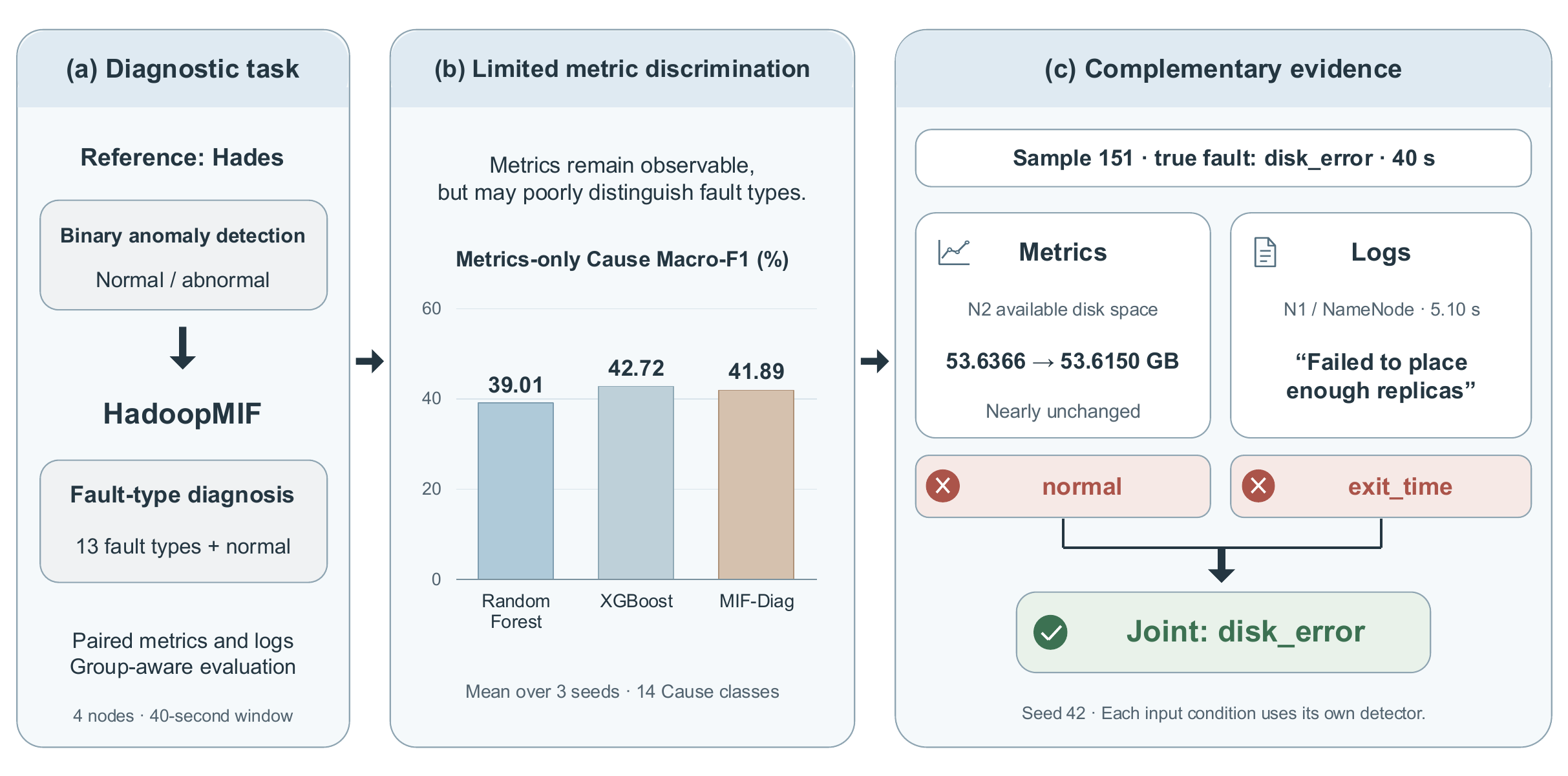}
\caption{Motivation for HadoopMIF. (a) Hades evaluates binary anomaly detection \citep{lee2023hades}, while HadoopMIF supports group-aware fault-type diagnosis with paired metrics and logs. (b) Metrics-only Cause Macro-F1 for random forest, XGBoost, and MIF-Diag illustrates limited fault-type discrimination. Results are averaged over three seeds and include normal operation and 13 fault types. (c) Sample 151 illustrates complementary evidence: available disk space changes little, and logs report a replica-placement warning. At seed 42, joint inputs correctly identify \fault{disk_error}, while both single-modality models misclassify it. Each input condition uses its own detector. Table~\ref{tab:modalities} reports the results for different input modalities, and Table~\ref{tab:cases} presents recorded fault examples.}
\label{fig:motivation}
\end{figure*}

To study this problem, we define \emph{metrics-insufficient faults} (MIFs) as cases where metrics collected within a monitoring window provide limited information for distinguishing fault types. We then construct HadoopMIF to evaluate fault diagnosis under this condition. HadoopMIF collects metrics and logs from four monitored nodes in a Hadoop cluster during normal operation and under 13 injected fault types. Each sample contains metrics and logs collected within the same monitoring window, together with a fault type label. The dataset contains 4,512 samples from 101 collection groups. The fault types cover storage, network communication, process behavior, job execution, and logging. For example, \fault{disk_error} and \fault{exit_time} can produce the same warning, \emph{Failed to place enough replicas}, while \fault{disk_full} can show useful changes in available disk space (Table~\ref{tab:cases}). These examples show that some log messages cannot distinguish fault types, while metrics can still provide useful diagnostic information. HadoopMIF also records collection-group identifiers to separate training and test data by group. Fault injection records provide additional labels for the affected component and node. Figure~\ref{fig:motivation} illustrates the diagnostic task, limited metric discrimination, and complementary evidence from metrics and logs.

To address fault diagnosis when metrics provide limited information, we propose MIF-Diag, which combines diagnostic information from logs with complementary information from metrics using a pretrained LLM. We first use feature extraction to obtain numerical features from metrics and content and statistical features from logs. Feature tokenization then converts these features into a fixed-length sequence of embeddings. Inspired by NetLLM's input and output adaptation design \citep{wu2024netllm}, we use pretrained Qwen3.5-2B as the backbone \citep{qwen2026release,qwen2026model}. The model jointly processes the embeddings, while attention pooling and classification heads produce diagnostic predictions. The input contains 33 embeddings regardless of log volume. We further use two-stage DoRA adapter transfer \citep{liu2024dora}. We first train the model to distinguish normal from faulty operation, then transfer the learned adapter parameters to initialize fault classification. The diagnosis model also predicts the recorded component and node targets. The original backbone weights remain frozen during training.

We evaluate MIF-Diag using three-fold group cross-validation, baseline comparisons, and ablation studies. On HadoopMIF, MIF-Diag achieves 89.72\% mean Cause Macro-F1, the macro-averaged F1 across normal operation and the 13 fault types. This exceeds XGBoost, the strongest baseline on average, by 0.29 percentage points. Using metrics alone and logs alone yields 41.89\% and 78.23\% Cause Macro-F1. Combining both improves performance to 89.72\%, an increase of 11.49 percentage points over logs alone. With fault detection decisions fixed, two-stage DoRA adapter transfer improves Cause Macro-F1 by 1.30 percentage points over direct fault classification training. We also train and evaluate the fault detection model on a public Spark dataset, achieving 87.77\% mean binary Macro-F1.

This work makes the following contributions:
\begin{itemize}
  \item We define metrics-insufficient faults and construct HadoopMIF with paired metrics and logs, labels for 13 injected fault types, and collection-group identifiers. The dataset supports fault diagnosis evaluation when metrics provide limited information for distinguishing fault types.
  \item We develop MIF-Diag, which uses feature extraction and feature tokenization to jointly model metrics and logs with a pretrained LLM. Two-stage DoRA adapter transfer uses parameters learned from fault detection to initialize fault classification.
  \item We evaluate MIF-Diag through baseline comparisons and ablation studies. MIF-Diag achieves 89.72\% mean Cause Macro-F1 on HadoopMIF, improving on logs alone by 11.49 percentage points. After dataset-specific training, the fault detection model also achieves 87.77\% mean binary Macro-F1 on public Spark data.
\end{itemize}

The rest of this paper is organized as follows. Section~\ref{sec:preliminaries} introduces the problem and related work. Section~\ref{sec:dataset} presents HadoopMIF. Section~\ref{sec:method} describes MIF-Diag. Section~\ref{sec:evaluation} reports the experimental results. Section~\ref{sec:discussion} discusses threats to validity, and Section~\ref{sec:conclusions} concludes the paper.

\section{Preliminaries}
\label{sec:preliminaries}

We study fault diagnosis when system metrics provide limited information for distinguishing fault types. We refer to such cases as metrics-insufficient faults (MIFs). Given a monitoring window, let $x=(M,L)$ denote a sample, where $M$ contains system metrics and $L$ contains timestamped log events from the monitored nodes.

Each sample has a fault type label $y_c\in\mathcal{C}$, where $\mathcal{C}$ includes normal operation and the fault types. We obtain the binary fault detection label from $y_c$:
\begin{equation}
y_b=\mathbb{I}[y_c\neq c_{\mathrm{normal}}].
\end{equation}
Fault detection determines whether the system is normal or abnormal, while fault classification identifies specific fault types \citep{bao2018execution,huang2024lofi}. We use Binary for fault detection and Cause for fault classification. Cause is the primary task. Component and Node are secondary tasks that predict the target components and nodes recorded during fault injection. Each distinct target set forms a class, and we evaluate these tasks separately.

\subsection{Related Work}
\label{sec:related}

\noindent\textbf{Fault diagnosis and benchmarks.}
Studies of Hadoop failures identify configuration, resource, network, and execution problems that require different corrective actions \citep{rabkin2013hadoop}. Graph-based methods combine logs and metrics to classify failures across Hadoop and Spark \citep{zasadzinski2018noops}. These studies motivate the need to distinguish specific fault types.

Existing datasets support different evaluation tasks. Loghub provides system logs, including HDFS and Hadoop collections, for log analysis \citep{zhu2023loghub}. Exathlon provides Spark time series with injected anomalies and labeled intervals for anomaly detection and explanation \citep{jacob2021exathlon}. Hades provides paired Spark metrics and logs for binary anomaly detection \citep{lee2023hades,lee2023sparkdata}. A review of log datasets also shows that data collection and label definitions affect evaluation results \citep{landauer2024critical}. Unlike these datasets, HadoopMIF provides paired metrics and logs with fault type labels and collection-group identifiers. It supports group-aware fault classification when metrics provide limited information for distinguishing fault types.

\noindent\textbf{Monitoring-based fault analysis.}
Existing methods use logs and metrics to detect anomalies and diagnose failures \citep{Tan2026LLMRCA,Huang2026OpsLens}. Log-based methods learn patterns from message templates, event sequences, and log content. Drain extracts log templates \citep{he2017drain}. DeepLog models event sequences using recurrent neural networks \citep{du2017deeplog}. LogAnomaly combines sequential and quantitative information, while LogBERT uses self-supervised learning \citep{meng2019loganomaly,guo2021logbert}. LogRobust addresses changes in log data, and NeuralLog learns representations directly from log messages \citep{zhang2019logrobust,le2021neurallog}. LoFI extracts fault descriptions and parameters from logs \citep{huang2024lofi}.

Log-based methods use pretrained models to learn log representations. LogFormer uses pretrained Transformers and adapters for log analysis across domains \citep{guo2024logformer}. LogLLaMA combines fine-tuning and reinforcement learning for anomaly detection \citep{yang2025logllama}. LogLLM combines BERT, a learned projector, and Llama for log-sequence classification \citep{guan2026logllm}. UnseenLog uses generated anomalous examples and iterative graph-model training to identify unseen anomalies in code files \citep{tang2026unseenlog}.

Metric-based methods analyze numerical time series. Anomaly Transformer models relationships between time points, while TimesNet models temporal patterns using two-dimensional representations \citep{xu2022anomaly,wu2023timesnet}. Multimodal methods further combine metrics and logs. \citet{farshchi2018metric} use log and metric correlations to select metrics and construct assertions for cloud-operation checks. SCWarn uses multimodal temporal modeling to identify problematic software changes \citep{zhao2021scwarn}. Hades combines hierarchical encoders and cross-modal attention for anomaly detection on Spark \citep{lee2023hades,hades2023software}. UAC-AD uses adversarial and contrastive learning for unsupervised multimodal anomaly detection \citep{liu2024uacad,uacad2024software,lee2023sparkdata}. FFAD uses a fusion graph and frequency-domain processing \citep{yang2025ffad}. ICeTEA combines a multimodal variational autoencoder with separate metric and log detectors \citep{wang2025icetea}.

These multimodal studies mainly evaluate anomaly detection. We instead study fault classification when metrics provide limited information for distinguishing fault types. We adapt NeuralLog and LogLLM as logs-only baselines, and Hades and UAC-AD as multimodal baselines for HadoopMIF (Section~\ref{sec:setup}).

\noindent\textbf{Pretrained model adaptation.}
Pretrained models require suitable inputs and trainable parameters to process monitoring features. Learned numerical embeddings support feature tokenization in tabular deep learning \citep{gorishniy2021tabular,gorishniy2022embeddings}. One Fits All and Time-LLM adapt pretrained language models to time-series analysis and forecasting \citep{lu2022universal,zhou2023onefits,jin2024timellm}. NetLLM converts numerical features into token embeddings and uses task-specific prediction heads with a frozen backbone \citep{wu2024netllm}. LoRA and DoRA adapt pretrained models by training a small set of parameters \citep{hu2022lora,liu2024dora}. MIF-Diag uses feature tokenization to jointly process metrics and logs with a pretrained LLM. We further use two-stage DoRA adapter transfer to initialize fault classification with parameters learned during fault detection.

\section{Benchmark}
\label{sec:dataset}

We construct HadoopMIF to evaluate fault diagnosis when metrics provide limited information for distinguishing fault types. The dataset contains paired metrics and logs collected during normal operation and fault injection in a Hadoop cluster.

\subsection{Data Collection}

We collect monitoring data from a four-node Hadoop 3.3.6 cluster running MapReduce jobs on HDFS and YARN. The master node $N_1$ hosts NameNode and ResourceManager, while workers $N_2,N_3,N_4$ host DataNode and NodeManager. We execute MapReduce jobs, including a WordCount baseline through Hadoop Streaming, together with fault-specific programs. During normal execution and fault injection, we collect metrics through Prometheus and logs through Loki and Hadoop log sources.

Each execution produces a record containing monitoring observations and fault injection information. We use the first 40 seconds from the record start as the monitoring window. Logs cover $[0,40)$ seconds, while metrics are sampled at 0, 10, 20, and 30 seconds. The collection scheduler organizes executions into batches, with a separate record directory for each execution. Records from the same batch have the same collection-group identifier. Application identifiers, execution times, and batch identifiers are used to associate records but are excluded from model inputs.

The initial collection contains 5,000 records. We exclude 452 normal-labeled records whose metric histories overlap recorded fault intervals and 36 fault-labeled records without a resolved target application identifier. The latter include 30 records from an additional injection category and six \fault{disk_full} records. The resulting HadoopMIF dataset contains 4,512 samples from 101 collection groups, with 15 to 49 samples per group. We retain the scheduled fault labels without automatic relabeling. These exclusions use collection records and observation quality rather than model predictions.

\subsection{Fault Types and Labels}

HadoopMIF contains 4,048 normal samples and 464 faulty samples covering 13 injected fault types. These faults involve storage, network communication, process behavior, job execution, and logging. Table~\ref{tab:classes} reports the sample counts for each class.

\begin{table}[t]
\caption{HadoopMIF sample counts for normal operation and the 13 injected fault types. The dataset contains 4,512 samples from 101 collection groups.}
\label{tab:classes}
\centering\small
\begin{tabular}{lr@{\hspace{1em}}lr}
\toprule
Class & Count & Class & Count \\
\midrule
\fault{data_skew} & 35 & \fault{network_loss} & 35 \\
\fault{disk_error} & 55 & \fault{process_restart} & 40 \\
\fault{disk_full} & 24 & \fault{runtime_delta} & 30 \\
\fault{exit_time} & 30 & \fault{task_fail} & 35 \\
\fault{heartbeat_timeout} & 45 & \fault{wait_time} & 30 \\
\fault{log_level_change} & 30 & normal & 4,048 \\
\fault{long_tail} & 30 & & \\
\fault{network_latency} & 45 & & \\
\midrule
\multicolumn{3}{l}{Total} & 4,512 \\
\bottomrule
\end{tabular}
\end{table}

Each sample has a Cause label based on the scheduled injection scenario. Normal samples come from executions scheduled without fault injection. Fault injection records also provide labels for the affected component and node sets. Component contains six classes with 464 labeled samples, while Node contains three classes with 419 labeled samples. Samples without a recorded target do not receive a label for that task. We keep records from the same collection group together during evaluation.

Different fault types can produce similar monitoring observations. For example, \fault{disk_error} and \fault{exit_time} can produce the same warning, \emph{Failed to place enough replicas}. In contrast, \fault{disk_full} can produce useful changes in available disk space (Table~\ref{tab:cases}). These cases allow us to examine how metrics and logs contribute to distinguishing fault types.

\section{Method}
\label{sec:method}

\begin{figure*}[t]
\centering
\includegraphics[width=\textwidth]{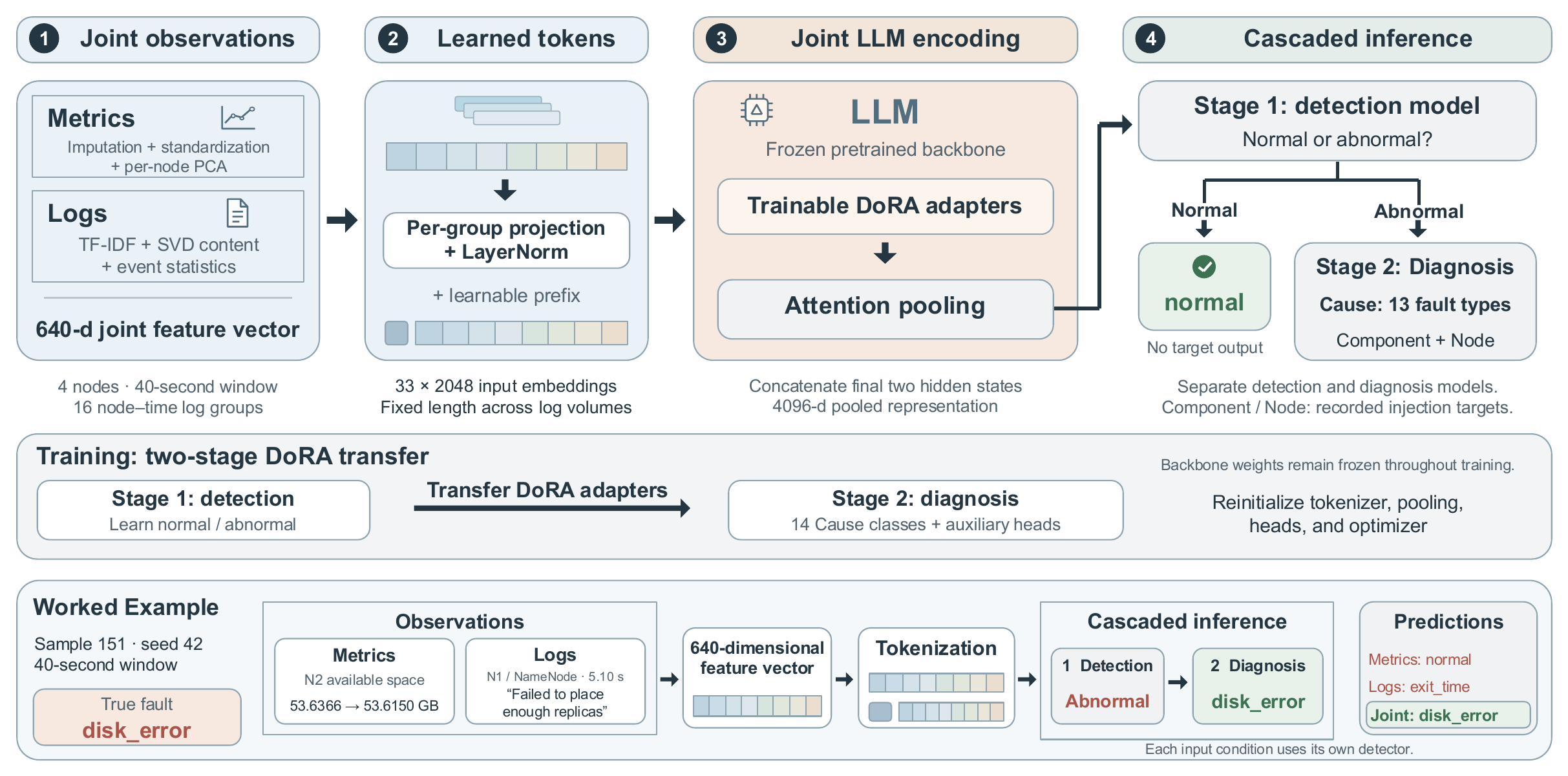}
\caption{Overview of MIF-Diag. Feature extraction and feature tokenization convert metrics and logs into embeddings for a pretrained backbone with trainable DoRA adapters. The adapter learned during binary fault detection initializes the diagnosis model. During inference, the detection model determines whether fault type, component, and node predictions are reported.}
\label{fig:architecture}
\end{figure*}

We propose MIF-Diag to combine diagnostic information from logs with useful information from metrics. Figure~\ref{fig:architecture} shows the overall architecture. We first extract numerical features from both monitoring sources and convert them into embeddings for a pretrained LLM. We use two-stage DoRA adapter transfer to initialize the diagnosis model with parameters learned during fault detection. During inference, the fault detection model determines whether the system is normal or abnormal. The diagnosis model then predicts the fault type and the recorded component and node targets for samples detected as abnormal.

\subsection{Feature Extraction and Tokenization}
\label{sec:preprocessing}

We use feature extraction to convert numerical metrics and variable-length logs into fixed-size representations. Metric features are organized by node, while log features are organized by node and time interval.

For each metric sampling time, we use the latest value whose recorded query-evaluation timestamp does not exceed that time. We apply bounded forward filling when needed. Rate-based metrics may use observations before the sample start to calculate rates, but the resulting features correspond to the designated sampling times. For each node, we organize metrics by series family, identifying attributes, and sampling time. We fill missing values using the median of each feature in the training data and standardize the values. We then apply principal component analysis (PCA) to obtain 32 features per node. Concatenating the features from four nodes and standardizing them gives 128 metric features.

For logs, we divide each node's monitoring window into 10-second intervals, producing 16 groups across four nodes. We remove placeholder identifiers and workload-name tokens. We then count words, component--word pairs, reporting components, and log severity levels. Component--word pairs link message content to the component that generated it. We select the 3,000 most frequent terms from the training groups and apply term frequency--inverse document frequency (TF-IDF) weighting with sublinear term frequencies. We then use truncated singular value decomposition (SVD) to obtain 24 content features per group.

We also extract eight statistical features from each group. These include the event count, the proportions of INFO, WARN, ERROR, and DEBUG messages, the first and last event times divided by the window duration, and the number of distinct reporting components. We apply $\log(1+x)$ to event counts and distinct-component counts. Empty groups receive zero-valued statistics. Combining the 24 content features and eight statistical features gives 32 features per group. After standardization, we concatenate the 16 groups in node and time order to obtain 512 log features.

The final input contains 128 metric features and 512 log features, giving a 640-dimensional vector. We fit vocabularies, missing-value medians, TF-IDF weights, PCA and SVD projections, and standardization parameters using training samples from each fold. We apply these parameters without changes to validation and test samples. Fault labels are not used in feature extraction.

Feature tokenization converts the numerical features into embeddings that the pretrained backbone can process. Given the input vector $z\in\mathbb{R}^{640}$, we divide it into 32 consecutive groups $z_i\in\mathbb{R}^{20}$. Each group has a separate linear projection, followed by layer normalization (LN):
\begin{equation}
t_i=\operatorname{LN}(W_i z_i+b_i),\qquad i=1,\ldots,32,
\end{equation}
where $W_i\in\mathbb{R}^{d\times20}$, $b_i\in\mathbb{R}^{d}$, and $d$ is the backbone hidden dimension.

The groups follow the original feature order, so a group may contain features from different modalities, nodes, or log intervals. We prepend a learnable prefix token and apply dropout with rate 0.05 during training. This produces $E\in\mathbb{R}^{33\times d}$. We pass these embeddings directly to the backbone through \texttt{inputs\_embeds}, without using its word embedding lookup. The input therefore contains 33 embeddings regardless of the number of log messages. Under causal attention, later positions can use information from the prefix. Attention pooling then combines all output positions for classification.

\subsection{Model Architecture and Training}

We use the pretrained language-model backbone from \texttt{Qwen/Qwen3.5-2B} and keep its original weights frozen \citep{qwen2026model}. We use DoRA to adapt the backbone to metric and log features. Unlike LoRA, which learns low-rank weight updates \citep{hu2022lora}, DoRA separates weight magnitude and direction and learns both during adaptation \citep{liu2024dora}. The backbone has a hidden size of 2,048 and 24 layers, including 18 linear-attention layers and six full-attention layers. We apply DoRA to the query and value projections (\texttt{q\_proj} and \texttt{v\_proj}) in the six full-attention layers. We use rank 8, scaling parameter 16, and adapter dropout 0.05.

To obtain a representation for classification, we concatenate the final two hidden states at each position, giving $u_i\in\mathbb{R}^{2d}$ for $i=0,\ldots,32$, where position 0 corresponds to the prefix token. A learned query $q\in\mathbb{R}^{2d}$ assigns an attention weight to each position:
\begin{equation}
a_i=\frac{\exp(q^\top u_i/\sqrt{2d})}
{\sum_{j=0}^{32}\exp(q^\top u_j/\sqrt{2d})},
\qquad
h=\sum_{i=0}^{32}a_i u_i.
\end{equation}
Each classification head takes $h$ as input and produces class scores through hidden layers of sizes 512 and 256. The heads use LN, Gaussian error linear unit (GELU) activations, and dropout. The detection model has a Binary head, while the diagnosis model has Cause, Component, and Node heads that use the same pooled representation $h$.

We train the model in two stages. In Stage 1, we train the Binary model for 15 epochs to distinguish normal operation from faulty operation. We select the checkpoint with the highest validation Binary Macro-F1. In Stage 2, we transfer the DoRA adapter parameters from Stage 1 to initialize the diagnosis model. We reinitialize the feature projections, attention pooling, classification heads, and optimizer state. We then jointly train Cause, Component, and Node for 20 epochs and select the checkpoint with the highest validation Cause Macro-F1. Both stages use the same training samples, and Binary labels are computed from Cause labels. Section~\ref{sec:rq3} compares this procedure with direct fault classification training using a newly initialized adapter.

The Component and Node labels come from the fault injection records described in Section~\ref{sec:dataset}. In HadoopMIF, each fault type maps to a fixed Component class and, when available, a fixed Node class:
\begin{equation}
y_{\mathrm{comp}}=g_{\mathrm{comp}}(y_c),
\qquad
y_{\mathrm{node}}=g_{\mathrm{node}}(y_c).
\end{equation}
These mappings apply to faulty samples with the corresponding target labels. Different fault types can have the same component or node target. We use these labels to train the corresponding classification heads. Because the target labels depend on the injected fault types in HadoopMIF, Component and Node measure how well the model predicts the recorded injection targets. We use Cause Macro-F1 as the primary evaluation metric and Component and Node Macro-F1 as secondary metrics. Section~\ref{sec:rq3} compares these heads with a direct mapping from Cause predictions to injection targets learned from training labels.

We train the diagnosis model using the sum of the available classification losses:
\begin{equation}
\mathcal{L}=\mathcal{L}_{\mathrm{cause}}
+\mathcal{L}_{\mathrm{comp}}
+\mathcal{L}_{\mathrm{node}}.
\end{equation}
Each loss uses class-weighted cross-entropy with label smoothing of 0.05. Class weights are computed from the training-label counts. Missing Component and Node labels are masked during training, so normal samples contribute to the Cause loss but not to the secondary losses. Table~\ref{tab:auxcontrol} compares joint training with Cause-only training under the same initialization.

We use AdamW with a learning rate of $3\times10^{-4}$ for the adapter and $10^{-3}$ for other trainable parameters. We set weight decay to 0.01 and use a cosine learning rate schedule. The batch size is eight, with gradient accumulation over two steps. We clip gradients at norm 1.0 and use bfloat16 for backbone computation. The diagnosis model trains approximately 8.53 million parameters in the feature tokenizer, attention pooling, classification heads, and DoRA adapter. The original backbone weights remain frozen.

\subsection{Inference}

During training, the Cause head learns to classify normal operation and the fault types. During inference, we combine the selected Binary detection model and the diagnosis model. The Binary model first predicts whether the input is normal or abnormal. If Binary predicts normal operation, we output the normal class without component or node predictions. If Binary predicts an abnormal state, the diagnosis model selects a fault type and predicts its component and node targets.

Each head produces class probabilities $p_t(y\mid x)$ for task $t\in\{b,c,\mathrm{comp},\mathrm{node}\}$. Without restrictions, the predicted class is
\begin{equation}
\hat y_t(x)=\operatorname*{arg\,max}_{y\in\mathcal{Y}_t}p_t(y\mid x).
\end{equation}
Here $\mathcal{Y}_b=\{0,1\}$ represents normal and abnormal states, $\mathcal{Y}_c=\mathcal{C}$ contains normal operation and the fault types, and the remaining class sets contain the predefined component and node targets.

Let $\mathcal{F}=\mathcal{C}\setminus\{c_{\mathrm{normal}}\}$ denote the fault types. When Binary predicts an abnormal state, we exclude the normal class from the Cause prediction:
\begin{equation}
\hat c_{\mathcal{F}}(x)=
\operatorname*{arg\,max}_{k\in\mathcal{F}}p_c(k\mid x).
\end{equation}
The final predictions are
\begin{equation}
\hat{\mathbf{y}}(x)=
\begin{cases}
(c_{\mathrm{normal}},\bot,\bot),&\hat y_b(x)=0,\\
(\hat c_{\mathcal{F}}(x),\hat y_{\mathrm{comp}}(x),\hat y_{\mathrm{node}}(x)),&\hat y_b(x)=1,
\end{cases}
\end{equation}
where the outputs are ordered as Cause, Component, and Node, and $\bot$ means that no target prediction is reported.

Component and Node predict target sets, which may contain multiple components or nodes. If Binary fails to detect a fault, the final Cause prediction is incorrect. The missed detection also counts as a false negative for each secondary task with an available target label. Section~\ref{sec:rq1} evaluates the effect of excluding the normal class during inference.

\section{Experimental Evaluation}
\label{sec:evaluation}

We evaluate MIF-Diag by answering the following research questions:
\begin{itemize}
\item \textbf{RQ1:} How does MIF-Diag compare with existing fault diagnosis methods?
\item \textbf{RQ2:} How does combining metrics and logs affect fault diagnosis?
\item \textbf{RQ3:} How do model design and training strategies affect diagnosis performance?
\item \textbf{RQ4:} How does MIF-Diag perform on public Spark anomaly detection data?
\end{itemize}

\subsection{Experiment Setup}
\label{sec:setup}

\noindent\textbf{Datasets.}
We evaluate MIF-Diag on HadoopMIF and the public Spark dataset released with Hades~\citep{lee2023hades,lee2023sparkdata}. HadoopMIF provides paired metrics and logs with fault type and injection-target labels for fault diagnosis (Section~\ref{sec:dataset}). The Spark dataset provides paired observations with binary anomaly labels for a separate fault detection experiment.

For HadoopMIF, we use three-fold stratified group cross-validation. Each collection group belongs to one test fold, and the remaining groups provide training and validation candidates. Each sample has a dependency interval of $[-360,+300)$ seconds relative to its start. We first remove validation candidates whose intervals overlap any test interval. We then remove training candidates whose intervals overlap the test or retained validation intervals. The resulting partitions have distinct collection groups and no overlapping dependency intervals across partitions. The test folds remain unchanged and cover all 4,512 samples exactly once (Table~\ref{tab:splits}).

\begin{table}[t]
\caption{HadoopMIF grouped partitions. Excluded counts training and validation candidates removed for overlapping dependency intervals. The disjoint test sets cover all 4,512 samples.}
\label{tab:splits}
\centering\footnotesize
\setlength{\tabcolsep}{3pt}
\begin{tabular}{lrrrr}
\toprule
Fold & Training & Validation & Test & Excluded \\
\midrule
0 & 1,898 & 998 & 1,461 & 155 \\
1 & 1,837 & 995 & 1,528 & 152 \\
2 & 1,870 & 966 & 1,523 & 153 \\
\bottomrule
\end{tabular}
\end{table}

\noindent\textbf{Evaluation Metrics.}
We use Macro-F1 to give equal weight to each class despite class imbalance. Cause Macro-F1 is the primary metric, computed from Binary-gated predictions over normal operation and the 13 fault types. Binary Macro-F1 evaluates fault detection on all 4,512 samples. We combine out-of-fold predictions before computing each score, so every sample contributes once. Component and Node Macro-F1 evaluate injection-target predictions on their 464 and 419 labeled samples. Samples without valid target labels are excluded. Missed Binary detections count as false negatives for the true target class without introducing an additional class. For training-strategy comparisons, we compute 95\% paired bootstrap confidence intervals using 2,000 resamples of collection groups from the predictions of fixed trained models. Section~\ref{sec:rq1} examines the final decoding rule.

\noindent\textbf{Baseline Models.}
We compare MIF-Diag with the following methods:
\begin{itemize}
\item \textbf{Conventional classifiers:} Logistic regression (LR), random forest (RF), XGBoost~\citep{chen2016xgboost}, and support vector machine (SVM).
\item \textbf{Neural classifiers:} MLP, parameter-matched MLP, Transformer, and one-dimensional convolutional neural network (CNN1D).
\item \textbf{Log-based methods:} NeuralLog~\citep{le2021neurallog} and LogLLM~\citep{guan2026logllm}, including its original and Qwen-based configurations.
\item \textbf{Multimodal methods:} Hades~\citep{lee2023hades}, UAC-AD~\citep{liu2024uacad}, TVDiag~\citep{xie2026tvdiag}, and late fusion of metric and log predictions.
\end{itemize}
Conventional and neural classifiers use the same 640 numerical features as MIF-Diag. NeuralLog and LogLLM use up to 128 uniformly sampled log messages in chronological order, while numerical log features use all messages. NeuralLog uses supervised classification heads. LogLLM uses task-specific prompts and labels with Llama-3-8B or Qwen3.5-2B, with up to 100 tokens per message for its BERT encoder. Hades uses its original metric and log representations from the same 40-second monitoring window with task-specific classifiers. We adapt Hades and UAC-AD for supervised fault classification.

For UAC-AD~\citep{liu2024uacad,uacad2024software}, we use source revision \texttt{e744f0f6368e}, four metric time steps, and log features concatenated across nodes within each interval. We retain reconstruction, unmatched-pair margin, and adversarial losses. Detection trains on normal samples for up to 50 epochs with patience five and a validation-selected anomaly threshold. A supervised Cause head then trains with the retained objectives for 20 epochs. We search learning rates of $10^{-3}$, $3\times10^{-4}$, and $10^{-4}$ and select Binary and Cause configurations separately using validation scores.

TVDiag~\citep{xie2026tvdiag} was originally developed for root cause localization and failure type identification in microservice-based systems. We include it as a graph-based multimodal baseline and adapt its graph encoder and contrastive learning objectives to HadoopMIF using the same 640 metric--log features and grouped partitions as the other numerical baselines. We retain GraphSAGE, the classifier, and the supervised contrastive loss from source revision \texttt{cf6f33488703}. Graph edges represent reporter--referenced node relationships observed in logs. Binary and Cause models are trained independently using class-weighted cross-entropy, log-view supervised contrastive learning with the corresponding task labels, and metric--log contrastive learning. Single-class batches omit the supervised contrastive term. This adaptation excludes root localization, root-label-dependent augmentation, and dynamic task weighting.

\noindent\textbf{Implementation Details.}
We use fixed data partitions and vary training randomness with seeds 42, 84, and 126. We select hyperparameters and checkpoints using validation data within each fold. The search spaces contain 27 configurations for LR, 32 for RF, 29 for XGBoost, 12 for SVM, eight each for MLP, parameter-matched MLP, Transformer, and CNN1D, six for NeuralLog, and three for each LogLLM backbone. We use the same search spaces at seeds 42 and 84. For TVDiag, we search learning rates of $3\times10^{-4}$ and $10^{-4}$ for up to 500 epochs with patience ten, selecting Binary and Cause checkpoints and learning rates separately by their validation Macro-F1. Binary predictions use a fixed threshold of 0.5. Checkpoint selection uses unrestricted head predictions, while final evaluation applies Binary gating and restricts abnormal Cause predictions to fault types (Section~\ref{sec:method}). The main comparison uses each method's own detector, including late fusion. We also compare diagnosis models using the same-seed MIF-Diag detector (Table~\ref{tab:detectors}). The modality comparisons use this detector for late fusion.

We report mean and sample standard deviation (SD) across seeds for modality, training-strategy, and TVDiag comparisons. The full baseline suite uses seeds 42 and 84, while TVDiag, late fusion, and RF and XGBoost modality controls also include seed 126. The main comparison table presents seed 84, which gives MIF-Diag its highest observed Cause score. Tables~\ref{tab:detectors} and~\ref{tab:modalityseeds} report the other runs. We compute Hadoop scores from pooled out-of-fold predictions and calculate means, SDs, and gains before rounding to two decimal places.

\subsection{RQ1: Overall Diagnosis Performance}
\label{sec:rq1}

We compare MIF-Diag with existing methods on HadoopMIF. Across seeds 42, 84, and 126, MIF-Diag achieves $89.72\%\pm0.56\%$ Cause Macro-F1, compared with $89.43\%\pm0.41\%$ for XGBoost, a mean difference of 0.29 percentage points (Table~\ref{tab:modalities}). The ranking varies across seeds. The seed-42 difference is 0.03 points (Table~\ref{tab:detectors}), while XGBoost achieves 89.86\% at seed 126 compared with 89.37\% for MIF-Diag (Table~\ref{tab:modalityseeds}).

Table~\ref{tab:main} presents the detailed comparison at seed 84. Cause is the primary fault classification task, while Binary measures fault detection and Component and Node evaluate the recorded injection targets. Numerical baselines use the same 640 features. Log-based and multimodal adaptations use the representations described in Section~\ref{sec:setup}.

\begin{table*}[t]
\caption{Overall HadoopMIF comparison at seed 84. Values are Macro-F1 (\%) from pooled out-of-fold predictions. Each method uses its own detector. Component and Node classify injection-target sets. M: metrics; L: logs; n/a: no corresponding output. Bold marks the highest score in each column.}
\label{tab:main}
\centering\footnotesize
\setlength{\tabcolsep}{4pt}
\begin{tabular}{llrrrr}
\toprule
Method & Input & Binary & \textbf{Cause} & Component & Node \\
\midrule
\multicolumn{6}{l}{\textit{Conventional classifiers}} \\
Logistic regression & M+L & 99.76 & 87.01 & 91.80 & 91.17 \\
Random forest & M+L & 99.82 & 86.34 & 93.22 & 90.02 \\
XGBoost & M+L & \textbf{99.94} & 89.03 & 93.29 & 91.64 \\
SVM & M+L & 97.44 & 74.91 & 89.69 & 85.79 \\
\midrule
\multicolumn{6}{l}{\textit{Neural classifiers using numerical features}} \\
MLP & M+L & 99.40 & 83.77 & 93.67 & 90.45 \\
MLP, matched size & M+L & 98.92 & 81.60 & 92.35 & 89.61 \\
Transformer & M+L & 99.70 & 86.50 & 92.41 & 86.43 \\
CNN1D & M+L & 97.59 & 81.97 & 87.99 & 77.05 \\
\midrule
\multicolumn{6}{l}{\textit{Log-message methods}} \\
NeuralLog & L & 99.58 & 58.38 & 72.47 & 68.88 \\
LogLLM & L & 98.68 & 25.98 & 26.16 & 45.61 \\
LogLLM, Qwen & L & 96.80 & 27.31 & 33.72 & 37.20 \\
\midrule
\multicolumn{6}{l}{\textit{Multimodal comparison methods}} \\
Hades, adapted & M+L & 98.20 & 38.49 & 57.10 & 50.94 \\
UAC-AD, adapted & M+L & 72.49 & 50.96 & n/a & n/a \\
TVDiag, adapted & M+L & 97.63 & 84.80 & n/a & n/a \\
Late fusion & M+L & 99.52 & 82.88 & n/a & n/a \\
\midrule
MIF-Diag, metrics only & M & 85.50 & 41.14 & 55.53 & 45.17 \\
MIF-Diag, logs only & L & 99.52 & 76.83 & 89.92 & 83.85 \\
\textbf{MIF-Diag, joint} & M+L & 99.70 & \textbf{90.37} & \textbf{95.70} & \textbf{93.67} \\
\bottomrule
\end{tabular}
\end{table*}

At seed 84, MIF-Diag achieves 90.37\% Cause Macro-F1, exceeding XGBoost by 1.34 percentage points. It also achieves the highest Component and Node scores of 95.70\% and 93.67\%, while XGBoost achieves the highest Binary score of 99.94\%. Although MIF-Diag leads at this seed, its mean improvement over XGBoost is small.

\noindent\textbf{Detector comparisons.}
Table~\ref{tab:detectors} compares each method's complete pipeline (Own) with the same-seed MIF-Diag detector (Shared). Late-fusion weights are selected separately for these conditions using validation data. The detector substantially affects some methods. At seed 84, UAC-AD increases from 50.96\% to 85.80\% Cause Macro-F1 with the MIF-Diag detector, while MIF-Diag achieves 90.37\% under the same condition. Across three seeds, MIF-Diag exceeds the TVDiag adaptation ($84.60\pm0.92$\% mean Cause Macro-F1) by 5.12 percentage points when each method uses its own detector. With the same detector, the TVDiag adaptation achieves $86.92\pm1.57$\%, and the mean difference is 2.80 points.

\begin{table*}[t]
\caption{HadoopMIF Cause Macro-F1 (\%) with each method's own detector (Own) and the same-seed MIF-Diag detector (Shared). M: metrics; L: logs. Bold marks the highest score in each column.}
\label{tab:detectors}
\centering\footnotesize
\setlength{\tabcolsep}{4pt}
\begin{tabular}{llrrrr}
\toprule
 & & \multicolumn{2}{c}{Seed 42} & \multicolumn{2}{c}{Seed 84} \\
\cmidrule(lr){3-4}\cmidrule(lr){5-6}
Method & Input & Own & Shared & Own & Shared \\
\midrule
Logistic regression & M+L & 86.87 & 87.31 & 87.01 & 87.07 \\
Random forest & M+L & 86.42 & 86.46 & 86.34 & 86.19 \\
XGBoost & M+L & 89.41 & 89.42 & 89.03 & 88.79 \\
SVM & M+L & 74.91 & 76.10 & 74.91 & 76.01 \\
MLP & M+L & 83.65 & 83.99 & 83.77 & 84.07 \\
MLP, matched size & M+L & 83.11 & 83.40 & 81.60 & 82.47 \\
Transformer & M+L & 86.59 & 86.66 & 86.50 & 86.60 \\
CNN1D & M+L & 81.41 & 85.27 & 81.97 & 84.12 \\
NeuralLog & L & 53.67 & 54.15 & 58.38 & 58.42 \\
LogLLM & L & 24.82 & 25.86 & 25.98 & 26.69 \\
LogLLM, Qwen & L & 30.32 & 33.52 & 27.31 & 28.45 \\
Hades, adapted & M+L & 31.02 & 31.41 & 38.49 & 38.66 \\
UAC-AD, adapted & M+L & 47.56 & 85.95 & 50.96 & 85.80 \\
TVDiag, adapted & M+L & 85.41 & 87.61 & 84.80 & 88.03 \\
Late fusion & M+L & 86.68 & 87.08 & 82.88 & 83.01 \\
\midrule
MIF-Diag, metrics only & M & 42.38 & 47.68 & 41.14 & 47.96 \\
MIF-Diag, logs only & L & 79.86 & 80.05 & 76.83 & 76.93 \\
\textbf{MIF-Diag, joint} & M+L & \textbf{89.44} & \textbf{89.44} & \textbf{90.37} & \textbf{90.37} \\
\bottomrule
\end{tabular}
\end{table*}

\noindent\textbf{Decoding check.}
We also examine the final inference rule using the same seed-84 Binary and diagnosis checkpoints. Restricting Cause predictions to fault types after abnormal detection changes three predictions and reduces Cause Macro-F1 from 90.69\% to 90.37\%. The number of Binary-abnormal predictions paired with a normal Cause prediction decreases from three to zero. Binary, Component, and Node predictions remain unchanged. This rule keeps the final Cause prediction consistent with Binary detection, although it slightly reduces the measured Cause score.

\fdbox{
\textbf{Answer to RQ1.}
MIF-Diag achieves competitive fault classification performance on HadoopMIF, slightly exceeding XGBoost on average. However, the ranking varies across seeds.
}

\subsection{RQ2: Contributions of Metrics and Logs}
\label{sec:rq2}

\noindent\textbf{Overall modality comparison.}
Table~\ref{tab:modalities} compares metrics-only, logs-only, and joint inputs for MIF-Diag, RF, and XGBoost. All conditions use the same samples, partitions, and preprocessing. MIF-Diag sets unused-modality coordinates to zero after standardization, while RF and XGBoost use the corresponding metric and log features. Each input condition uses its own detection and diagnosis models. RF and XGBoost search the same 32 and 29 hyperparameter configurations for each modality, selecting Binary and Cause models separately by validation Macro-F1.

\begin{table*}[t]
\caption{HadoopMIF Cause Macro-F1 (\%): mean $\pm$ sample SD over seeds 42, 84, and 126. Each input condition uses its own detector; late fusion uses the same-seed joint-input detector. Gains use unrounded means, in percentage points (pp). n/a: not evaluated. Bold marks the highest joint-input mean.}
\label{tab:modalities}
\centering\footnotesize
\setlength{\tabcolsep}{3pt}
\begin{tabular}{lrrrrrr}
\toprule
Method & Metrics only & Logs only & Joint & Late fusion & \shortstack{Gain over Logs\\(pp)} & \shortstack{Gain over Late\\(pp)} \\
\midrule
Random forest & $39.01\pm1.00$ & $78.47\pm0.12$ & $86.54\pm0.27$ & n/a & +8.07 & n/a \\
XGBoost & $42.72\pm0.11$ & $79.80\pm0.38$ & $89.43\pm0.41$ & n/a & +9.63 & n/a \\
\textbf{MIF-Diag} & $41.89\pm0.66$ & $78.23\pm1.53$ & \textbf{$89.72\pm0.56$} & $85.32\pm2.09$ & +11.49 & +4.40 \\
\bottomrule
\end{tabular}
\end{table*}

\begin{figure*}[t]
\centering
\includegraphics[width=\textwidth]{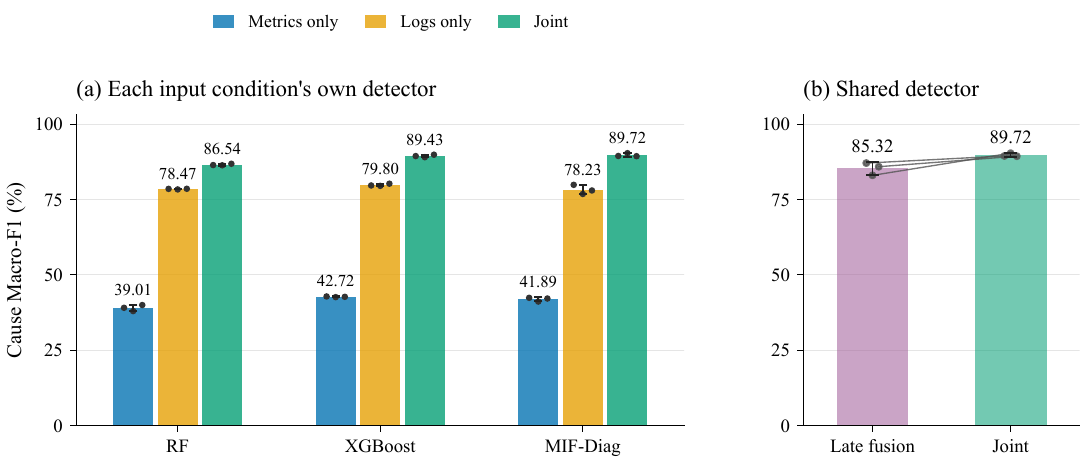}
\caption{Contributions of metrics and logs on HadoopMIF. (a) Metrics-only, logs-only, and joint-input Cause Macro-F1, with each input condition using its own detector. Bars show means, whiskers show sample SDs, and points show seeds 42, 84, and 126. (b) Joint feature processing versus probability-based late fusion under the same-seed MIF-Diag detector; lines connect paired seed results. Cause Macro-F1 includes normal operation and all 13 fault types.}
\label{fig:modalitycomparison}
\end{figure*}

Figure~\ref{fig:modalitycomparison} visualizes the modality comparison and paired joint-input and late-fusion results.

Joint inputs achieve the highest mean Cause Macro-F1 for all evaluated classifiers (Table~\ref{tab:modalities}). Metrics-only scores range from 39.01\% to 42.72\%, while logs-only scores range from 78.23\% to 79.80\%. Combining both improves on logs alone by 8.07 points for RF, 9.63 points for XGBoost, and 11.49 points for MIF-Diag. The improvement occurs in every evaluated seed (Table~\ref{tab:modalityseeds}). For Component and Node, MIF-Diag with joint inputs achieves 95.29\% and 91.81\% Macro-F1, exceeding logs-only inputs by 3.92 and 4.47 points. These results show that metrics provide useful information for fault diagnosis even when their independent classification performance is limited.

\begin{table*}[t]
\caption{HadoopMIF Cause Macro-F1 (\%) for individual runs. Each input condition uses its own detector; late fusion uses the same-seed joint-input detector. Gains are in percentage points (pp). n/a: not evaluated. Bold marks the highest joint-input score per seed among these classifiers.}
\label{tab:modalityseeds}
\centering\footnotesize
\setlength{\tabcolsep}{4pt}
\begin{tabular}{llrrrrrr}
\toprule
Method & Seed & Metrics only & Logs only & Joint & Late fusion & \shortstack{Gain vs. Logs\\(pp)} & \shortstack{Gain vs. Late\\(pp)} \\
\midrule
Random forest & 42 & 39.07 & 78.52 & 86.42 & n/a & +7.90 & n/a \\
Random forest & 84 & 37.98 & 78.33 & 86.34 & n/a & +8.01 & n/a \\
Random forest & 126 & 39.98 & 78.55 & 86.85 & n/a & +8.29 & n/a \\
XGBoost & 42 & 42.84 & 79.65 & 89.41 & n/a & +9.76 & n/a \\
XGBoost & 84 & 42.61 & 79.52 & 89.03 & n/a & +9.51 & n/a \\
XGBoost & 126 & 42.71 & 80.24 & \textbf{89.86} & n/a & +9.62 & n/a \\
MIF-Diag & 42 & 42.38 & 79.86 & \textbf{89.44} & 87.08 & +9.58 & +2.36 \\
MIF-Diag & 84 & 41.14 & 76.83 & \textbf{90.37} & 83.01 & +13.53 & +7.36 \\
MIF-Diag & 126 & 42.15 & 77.99 & 89.37 & 85.88 & +11.37 & +3.49 \\
\bottomrule
\end{tabular}
\end{table*}

\noindent\textbf{Multimodal fusion comparison.}
We compare joint feature processing with late fusion, which combines class probabilities from separately trained metric and log models. We select the fusion weight $w$ from $0,0.05,\ldots,1$ using validation data:
\begin{equation}
\begin{aligned}
p_{\mathrm{blend}}(c\mid x)
&=w p_M(c\mid M)\\
&\quad +(1-w)p_L(c\mid L).
\end{aligned}
\end{equation}
For Own detection, late fusion also combines Binary probabilities using a validation-selected weight. For Shared detection, it uses the same-seed joint-input MIF-Diag detector. Across the evaluated seeds, late fusion achieves $84.94\pm1.92$\% Cause Macro-F1 with Own and $85.32\pm2.09$\% with Shared. Under Shared detection, joint feature processing achieves 89.72\%, exceeding late fusion by 4.40 percentage points on average, with a positive difference in every seed (Table~\ref{tab:modalityseeds}).

We also compare MIF-Diag with the adapted UAC-AD model~\citep{liu2024uacad,uacad2024software}. With the same MIF-Diag detector, UAC-AD achieves 85.80\% Cause Macro-F1 at seed 84, compared with 90.37\% for MIF-Diag. The difference is 4.56 points at seed 84 and 3.49 points at seed 42 (Table~\ref{tab:detectors}). These comparisons separate fault classification performance from differences in fault detection. Section~\ref{sec:setup} describes the UAC-AD adaptation.

\noindent\textbf{Per-class results and case studies.}
We examine fault types that benefit from joint inputs and those that remain difficult to classify. Table~\ref{tab:allmodalclasses} reports mean F1 for all classes across seeds. We focus on \fault{disk_error} and \fault{exit_time}, which can produce similar replica-placement warnings, \fault{disk_full}, where storage metrics provide useful information, and \fault{runtime_delta}, where joint inputs reduce classification performance.

\begin{table*}[t]
\caption{HadoopMIF mean per-class F1 (\%) over seeds 42, 84, and 126, using each input condition's own detector. Gain is joint minus the higher single-modality mean, in percentage points (pp). Bold marks the highest displayed F1 per row, including displayed ties.}
\label{tab:allmodalclasses}
\centering\small
\begin{tabular}{lrrrr}
\toprule
Class & Metrics only & Logs only & Joint & Gain, pp \\
\midrule
\fault{data_skew} & 8.39 & 98.60 & \textbf{100.00} & +1.40 \\
\fault{disk_error} & 58.39 & 55.67 & \textbf{79.33} & +20.94 \\
\fault{disk_full} & 57.96 & 15.85 & \textbf{77.15} & +19.20 \\
\fault{exit_time} & 56.34 & 29.80 & \textbf{78.90} & +22.56 \\
\fault{heartbeat_timeout} & 44.91 & 98.49 & \textbf{100.00} & +1.51 \\
\fault{log_level_change} & 40.95 & \textbf{100.00} & \textbf{100.00} & 0.00 \\
\fault{long_tail} & 1.45 & 93.41 & \textbf{94.52} & +1.11 \\
\fault{network_latency} & 74.37 & \textbf{99.26} & \textbf{99.26} & 0.00 \\
\fault{network_loss} & 52.61 & 40.42 & \textbf{69.92} & +17.31 \\
normal & 97.26 & 99.88 & \textbf{99.95} & +0.07 \\
\fault{process_restart} & 30.04 & \textbf{100.00} & \textbf{100.00} & 0.00 \\
\fault{runtime_delta} & 19.44 & \textbf{80.81} & 70.07 & $-10.74$ \\
\fault{task_fail} & 12.84 & \textbf{97.22} & \textbf{97.22} & 0.00 \\
\fault{wait_time} & 31.54 & 85.80 & \textbf{89.81} & +4.01 \\
\bottomrule
\end{tabular}
\end{table*}

\begin{figure*}[t]
\centering
\includegraphics[width=0.94\textwidth]{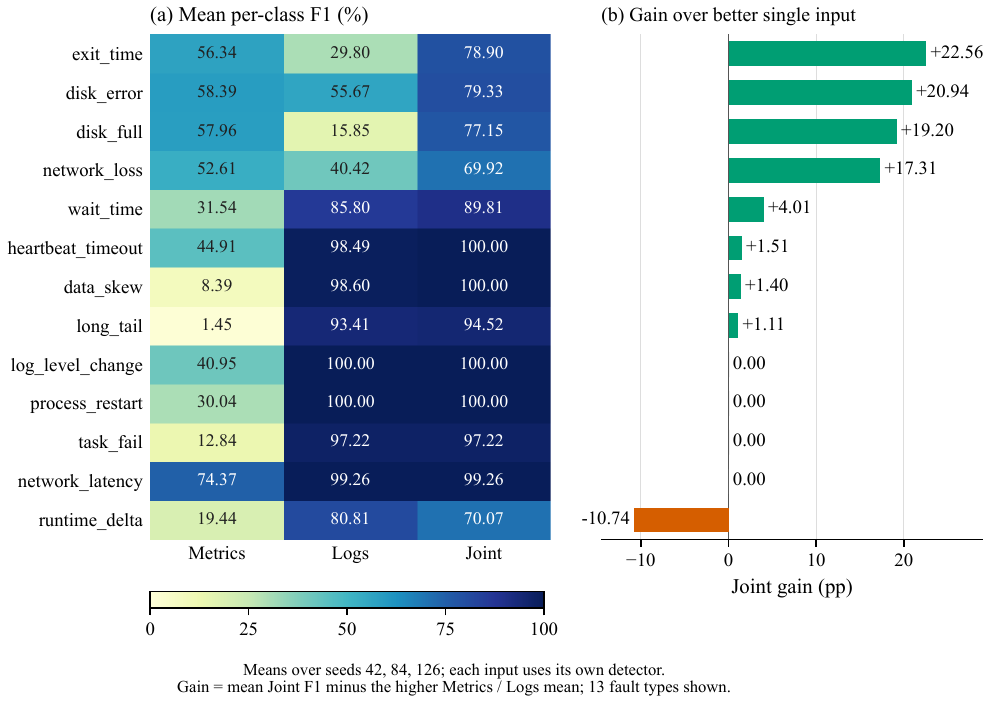}
\caption{Fault-specific contributions of joint inputs on HadoopMIF. (a) Mean per-class F1 over seeds 42, 84, and 126 for metrics-only, logs-only, and joint inputs. (b) Joint F1 minus the higher single-modality mean, in percentage points (pp), sorted by gain. Each input condition uses its own detector. All 13 fault types are shown; normal-operation scores remain in Table~\ref{tab:allmodalclasses}. Positive and negative changes show the benefits and remaining errors of joint-input diagnosis.}
\label{fig:classcomparison}
\end{figure*}

Figure~\ref{fig:classcomparison} presents the classwise scores and joint-input gains reported in Table~\ref{tab:allmodalclasses}.

Across the evaluated seeds, joint inputs achieve 79.33\% mean F1 for \fault{disk_error} and 78.90\% for \fault{exit_time}, exceeding the higher single-modality mean by 20.94 and 22.56 points. The improvement for \fault{disk_error} occurs in every seed. For \fault{disk_full}, logs-only inputs achieve 15.85\% mean F1, while metrics-only inputs achieve 57.96\%. Joint inputs increase the score to 77.15\%, a gain of 19.20 points over metrics alone. Joint inputs also improve \fault{network_loss} by 17.31 points over the higher single-modality mean. These results show that metrics can help distinguish fault types when logs provide limited diagnostic information.

Table~\ref{tab:cases} presents monitoring observations and predictions for selected HadoopMIF samples at seed 42. Samples 151 and 1225 contain the same replica-placement warning but have different fault labels. Both single-modality models misclassify these samples, while MIF-Diag with joint inputs correctly identifies \fault{disk_error} and \fault{exit_time}. Sample 105 contains a large decrease in available disk space. The joint model correctly identifies \fault{disk_full} in all three seeds.

\begin{table*}[t]
\caption{Three selected HadoopMIF samples and seed-42 predictions, each using its own detector. Observations cover 40 seconds; times are relative to the sample start and disk space is in decimal GB. Bold marks the correct joint-input prediction.}
\label{tab:cases}
\centering\small
\setlength{\tabcolsep}{4pt}
\begin{tabularx}{\textwidth}{p{0.15\textwidth}YYp{0.24\textwidth}}
\toprule
Sample and fault type & Log observations & Metric observations & Predicted fault type \\
\midrule
151\newline\fault{disk_error} & At 5.10 s, $N_1$/NameNode reports \emph{Failed to place enough replicas}. & $N_2$ available space stays near 53.6 GB, changing from 53.6366 to 53.6150 GB. & Metrics: normal\newline Logs: \fault{exit_time}\newline Joint: \textbf{\fault{disk_error}} \\
\addlinespace
1225\newline\fault{exit_time} & At 5.37 s, $N_1$/NameNode reports the same replica-placement warning. & $N_2$ available space changes from 50.7096 to 50.7076 GB. & Metrics: \fault{network_latency}\newline Logs: \fault{disk_error}\newline Joint: \textbf{\fault{exit_time}} \\
\addlinespace
105\newline\fault{disk_full} & Logs include common directory-permission and initialization warnings. & $N_2$ available space decreases from 53.77 GB at 20 s to 8.09 GB at 30 s. & Metrics: \fault{disk_full}\newline Logs: \fault{network_loss}\newline Joint: \textbf{\fault{disk_full}} \\
\bottomrule
\end{tabularx}
\end{table*}

We select inspection cases by taking the first record for each method, task, true class, and prediction-correctness pattern. The patterns cover cases where MIF-Diag is correct and the comparator is incorrect, the reverse, and cases where both are incorrect. This produces 103 unique records, including 25 with replica-placement warnings across normal operation and 11 fault types. The joint predictions for samples 151 and 105 remain correct across all seeds, while sample 1225 is correct at seeds 42 and 84 but becomes \fault{network_loss} at seed 126. These observations concern the selected records. For the full set of 464 faulty samples at seed 42, joint inputs correctly classify 226 samples where logs alone is correct and metrics alone is incorrect, 41 samples with the reverse outcome, and 20 samples where both individual modalities are incorrect. The last group includes samples 151 and 1225. In total, joint inputs correct 61 errors made by the logs-only model.

\noindent\textbf{Remaining errors.}
Combining metrics and logs does not improve every prediction. At seed 42, the joint model misclassifies 30 faulty samples for which at least one single-modality model predicts the correct fault type. For example, sample 104 contains a directory-usage warning and a decrease in available disk space. The metrics-only model correctly identifies \fault{disk_full}, but the logs-only and joint models predict \fault{task_fail}.

Across three seeds, joint inputs achieve 70.07\% mean F1 for \fault{runtime_delta}, below the 80.81\% achieved by logs alone (Table~\ref{tab:allmodalclasses}). At seed 84, late fusion also performs better than joint inputs for this fault type, achieving 81.48\% F1 compared with 67.92\%. The strongest method also varies by fault type. XGBoost achieves 83.87\% F1 for \fault{disk_error} at seed 84, compared with 79.65\% for MIF-Diag. LR achieves 85.11\% for \fault{disk_full}, compared with 82.61\% for MIF-Diag. These results show that joint inputs can introduce errors despite their overall benefit.

\fdbox{
\textbf{Answer to RQ2.}
Combining metrics and logs improves fault classification across the evaluated models. MIF-Diag gains 11.49 percentage points over logs alone, although joint inputs can introduce errors for some fault types.
}

\subsection{RQ3: Ablation Studies}
\label{sec:rq3}

\noindent\textbf{Training strategy.}
Table~\ref{tab:training} compares two-stage DoRA adapter transfer with direct fault classification training. Direct training initializes the DoRA adapter from scratch and trains the diagnosis model for 35 epochs. Two-stage training first trains Binary for 15 epochs and then trains the diagnosis model for 20 epochs using the transferred adapter. Both procedures use the same grouped partitions and total training epochs. The detector and final decoding rule are fixed within each seed.

\begin{table*}[t]
\caption{HadoopMIF training-strategy comparison: mean $\pm$ sample SD of Macro-F1 (\%) over seeds 42, 84, and 126, with a shared detector within each seed. Increases and 95\% paired group-bootstrap intervals are in percentage points (pp). Bold marks the higher mean per task.}
\label{tab:training}
\centering\small
\begin{tabular}{lrrr}
\toprule
Training procedure & Cause & Component & Node \\
\midrule
Direct diagnosis, 35 epochs & $88.42\pm0.74$ & $93.69\pm1.69$ & $88.88\pm1.52$ \\
Two-stage, 15+20 epochs & \textbf{$89.72\pm0.56$} & \textbf{$95.29\pm0.42$} & \textbf{$91.81\pm1.71$} \\
Mean increase, pp & +1.30 & +1.60 & +2.93 \\
95\% confidence interval, pp & [0.05, 2.69] & [0.45, 2.88] & [0.89, 5.10] \\
\bottomrule
\end{tabular}
\end{table*}

\begin{figure}[!htbp]
\centering
\begin{minipage}{0.52\textwidth}
\centering
\includegraphics[width=\linewidth]{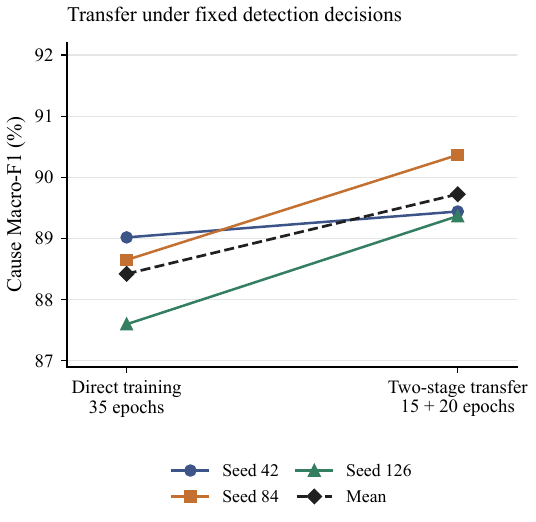}
\caption{Cause Macro-F1 for direct diagnosis training and two-stage adapter transfer. Colored lines connect the same seed; the dashed line connects the three-seed means. Detection decisions and final decoding are fixed within each seed.}
\label{fig:trainingtransfer}
\end{minipage}
\end{figure}

Figure~\ref{fig:trainingtransfer} shows the paired seed results for the two training procedures.

Two-stage training improves mean Cause Macro-F1 by 1.30 percentage points, with a 95\% paired group-bootstrap confidence interval of [0.05, 2.69]. Component and Node also improve by 1.60 and 2.93 points. The confidence intervals are conditional on the fixed trained models and collection groups. These results support the benefit of the evaluated training procedure, which combines training order with adapter initialization.

\FloatBarrier

\noindent\textbf{Backbone and model capacity.}
Table~\ref{tab:modelconfig} compares the backbone and model capacity settings. Under the same training procedure, Qwen3.5-2B achieves 89.72\% mean Cause Macro-F1, compared with 88.57\% for Llama-3.2-1B, a difference of 1.16 points using unrounded means. At seed 84, MIF-Diag achieves 90.37\%, while an MLP with a matched trainable parameter count achieves 81.60\%. Backbone replacement changes architecture, size, and pretraining together, while the MLP comparison controls trainable parameter count.

\begin{table}[t]
\caption{HadoopMIF Cause Macro-F1 (\%) for model controls. Panel A reports mean $\pm$ sample SD; B matches trainable parameter count; C varies the adapter under a shared detector within each seed.}
\label{tab:modelconfig}
\centering\footnotesize
\setlength{\tabcolsep}{3pt}
\begin{tabularx}{\columnwidth}{Yr}
\toprule
Configuration & Cause \\
\midrule
\multicolumn{2}{l}{\shortstack[l]{\textit{A: Backbones, seeds 42/84/126}\\\textit{Each pipeline's own detector}}} \\
Qwen3.5-2B, two-stage & $89.72\pm0.56$ \\
Llama-3.2-1B, two-stage & $88.57\pm0.47$ \\
\midrule
\multicolumn{2}{l}{\shortstack[l]{\textit{B: Matched parameter count, seed 84}\\\textit{Each method's own detector}}} \\
MLP, matched size & 81.60 \\
MIF-Diag & 90.37 \\
\midrule
\multicolumn{2}{l}{\shortstack[l]{\textit{C: Adapter controls, seeds 42/84}\\\textit{Shared MIF-Diag detector within seed}}} \\
Seed 42: frozen backbone and adapter & 90.24 \\
Seed 42: transferred, trainable adapter & 89.44 \\
\addlinespace
Seed 84: frozen backbone and adapter & 88.97 \\
Seed 84: reinitialized diagnosis adapter & 88.43 \\
Seed 84: transferred, trainable adapter & 90.37 \\
\bottomrule
\end{tabularx}
\end{table}

\noindent\textbf{Adapter and auxiliary task controls.}
We compare the transferred adapter with frozen and reinitialized adapter controls (Table~\ref{tab:modelconfig}). The frozen control keeps the pretrained backbone and adapter fixed throughout both stages while training the input and output modules. The reinitialization control resets the adapter before diagnosis. At seed 42, the frozen control scores higher than the transferred adapter. At seed 84, the transferred adapter outperforms both controls. These results show that the benefit of updating the transferred adapter varies across seeds.

We also examine whether Component and Node losses improve Cause classification. CauseOnly and JointMatched use the same Binary adapter and detector within each seed and fold. We match the initialization of the input projections, attention pooling, and Cause head by resetting the random state before training. Both configurations train for 20 epochs and select checkpoints using validation Cause Macro-F1. JointMatched adds Component and Node losses for samples with valid labels. These separately initialized controls differ from the original main-table runs. Table~\ref{tab:auxcontrol} shows improvements in two seeds and a decline in the remaining seed, giving a mean Cause change of $-0.18$ percentage points.

\begin{table}[t]
\caption{HadoopMIF Cause Macro-F1 (\%) with matched initialization and the same detector within each seed. Change is JointMatched minus CauseOnly, in percentage points (pp). Bold marks the higher score per pair.}
\label{tab:auxcontrol}
\centering\footnotesize
\setlength{\tabcolsep}{3pt}
\begin{tabular}{lrrr}
\toprule
Seed & CauseOnly & JointMatched & Change, pp \\
\midrule
42 & 89.22 & \textbf{90.11} & +0.88 \\
84 & 88.85 & \textbf{89.41} & +0.55 \\
126 & \textbf{87.90} & 85.92 & $-1.99$ \\
Mean $\pm$ SD & \textbf{$88.66\pm0.68$} & $88.48\pm2.24$ & $-0.18$ \\
\bottomrule
\end{tabular}
\end{table}

Finally, we compare the dedicated Component and Node heads with a direct mapping from Cause predictions to injection targets, estimated from the training labels. At seed 42, the mapping achieves 95.93\% Component and 93.30\% Node Macro-F1, exceeding the dedicated heads' 94.86\% and 90.31\%. This result reflects the fixed relationship between fault types and injection targets in HadoopMIF. Component and Node therefore evaluate prediction of the recorded targets rather than independent fault localization.

\fdbox{
\textbf{Answer to RQ3.}
Two-stage DoRA adapter transfer improves Cause Macro-F1 by 1.30 percentage points on average. Backbone selection affects performance, while auxiliary training does not consistently improve Cause classification.
}

\subsection{RQ4: Public Spark Anomaly Detection}
\label{sec:rq4}
\label{sec:spark}

We evaluate MIF-Diag's fault detection model on the public Spark dataset released with Hades~\citep{lee2023hades,lee2023sparkdata}. The dataset provides binary anomaly labels rather than fault types. We use the released \texttt{chunk\_10} windows, each containing ten time steps of eleven metrics and log input. A window is labeled abnormal if either modality indicates an anomaly. We divide the 10,227 labeled development windows into 8,188 training and 2,039 validation windows and evaluate on the fixed test set of 19,239 windows. All methods use the same processed labeled partitions. The semi-supervised Hades adaptation also uses 25,259 unlabeled windows.

We extract 110 metric features, 24 log content features using TF-IDF and SVD, and eight log statistics. These statistics describe message and word counts, distinct message and word counts, and the mean, minimum, maximum, and standard deviation of message length. We apply $\log(1+v)$ to these statistics. The resulting 142 features are divided into 32 consecutive groups, including 14 groups of width five and 18 groups of width four. Separate affine projections and layer normalization convert them into embeddings. A learnable prefix token and dropout of 0.05 produce 33 embeddings. Group boundaries may cross modalities.

We fit additional preprocessing on training data. We train the Qwen detection model with a newly initialized DoRA adapter, attention pooling, and a Binary head for up to 15 epochs, rather than transferring parameters from HadoopMIF. Qwen, Llama, and the small Transformer use three random seeds, while each Hades adaptation uses one initialization. We evaluate a fixed threshold of 0.5 and a threshold selected using the full validation set. The selected threshold remains fixed during testing.

\begin{table}[t]
\caption{Binary Macro-F1 (\%) on the 19,239-window Hades Spark test set. Qwen, Llama, and small Transformer scores are mean $\pm$ sample SD over three seeds; Hades adaptations use one initialization. Fixed uses threshold 0.5; Selected uses a threshold chosen on the full validation set. Bold marks the highest score in each column.}
\label{tab:spark}
\centering\footnotesize
\setlength{\tabcolsep}{3pt}
\begin{tabularx}{\columnwidth}{Yrr}
\toprule
Method & Fixed & Selected \\
\midrule
MIF-Diag detection (Qwen3.5-2B) & $86.62\pm1.23$ & $87.77\pm1.17$ \\
Llama-3.2-1B & $88.18\pm0.93$ & \textbf{$89.13\pm0.48$} \\
Small Transformer & \textbf{$88.67\pm0.47$} & $88.63\pm0.44$ \\
Hades, supervised adaptation & 81.21 & 81.35 \\
Hades, semi-supervised adaptation & 86.38 & 86.34 \\
\bottomrule
\end{tabularx}
\end{table}

Table~\ref{tab:spark} reports Binary Macro-F1 under fixed and validation-selected thresholds. With the selected threshold, MIF-Diag achieves 87.77\% mean Binary Macro-F1, exceeding the supervised and semi-supervised Hades adaptations. Llama-3.2-1B and the small Transformer achieve higher scores of 89.13\% and 88.63\%. Among the 19,239 Spark test windows, 13,166 (68.43\%) lack usable log input, including 2,302 anomalous windows. Another 72 windows are labeled abnormal through logs alone, with some temporal overlap. These conditions limit the conclusions that can be drawn about multimodal fusion. The experiment supports fault detection after training on Spark data, while HadoopMIF provides the evidence for fault classification when metrics have limited diagnostic information.

\fdbox{
\textbf{Answer to RQ4.}
MIF-Diag achieves 87.77\% Binary Macro-F1 on public Spark data after training on that dataset. It outperforms the evaluated Hades adaptations but not all competing detection models.
}

\section{Threats to Validity}
\label{sec:discussion}

\noindent\textbf{Construct validity.}
Cause labels identify injection scenarios. Component and Node classify their specified target sets and depend deterministically on Cause in this dataset, limiting their interpretation as independent fault localization. Numerical log features summarize content within node and time groups, reducing event-order and variable-value information. Case studies illustrate observations associated with predictions; the model receives their numerical features. Observation windows begin at the execution-record start. Physical injection times and underlying scrape or ingestion times were not independently established; temporal checks use recorded query-evaluation timestamps.

\noindent\textbf{Internal validity.}
Grouped partitions, temporal exclusion, and preprocessing fitted only on training data reduce information leakage. Checkpoint reloading and saved predictions were checked. The observation window and model choices were developed on HadoopMIF, and seed 84 was selected by observed Cause performance; the results remain development estimates. Numerical baselines share 640 features, while NeuralLog and LogLLM process at most 128 messages and Hades uses its own representation. Backbone replacement changes architecture, size, and pretraining together; adapter and joint-loss effects vary with initialization.

\noindent\textbf{External validity.}
HadoopMIF represents a controlled four-node platform with 13 injected fault types. Workloads, software versions, monitored metrics, and fault placements may change diagnostic performance. Results for the TVDiag adaptation depend on the numerical inputs, observed-log graph construction, and task changes used in HadoopMIF. Spark evaluates binary detection after dataset-specific training. Its test set contains 13,166 windows without usable logs, and the fitting scope of the released features' upstream standardization is unverified. Spark results therefore characterize detection under the specified protocol; HadoopMIF modality comparisons supply the evidence for joint-input diagnosis.

\noindent\textbf{Statistical conclusion validity.}
Three seeds measure initialization variability on fixed folds. Bootstrap intervals condition on the fixed trained models and resampled collection groups. Individual fault types contain 24 to 55 samples, so per-class F1 can change appreciably with a few prediction differences. Independent held-out data are needed to assess performance beyond these development conditions.

\section{Conclusion and Future Work}
\label{sec:conclusions}

We study fault diagnosis in big-data platforms when metrics provide limited information for distinguishing fault types. We define metrics-insufficient faults (MIFs) and construct HadoopMIF with paired metrics and logs for evaluation. We propose MIF-Diag, which combines diagnostic information from logs with complementary information from metrics using a pretrained LLM and two-stage DoRA adapter transfer. Across three seeds, MIF-Diag achieves 89.72\% mean Cause Macro-F1, improving on logs alone by 11.49 percentage points. Under fixed detection decisions, two-stage training further improves Cause Macro-F1 by 1.30 points. Classwise results show that multimodal fusion improves the diagnosis of several fault types, but can also introduce errors. Future work will extend the evaluation to more workloads, platforms, and fault injection settings. We will also investigate methods to reduce classification errors caused by multimodal fusion.

\section*{Data Availability Statement}
A replication package containing the HadoopMIF dataset, MIF-Diag source code, and experimental artifacts has been deposited on Zenodo as the \href{https://zenodo.org/records/24310523?token=eyJhbGciOiJIUzUxMiIsImlhdCI6MTc5NDk3MTYxOSwiZXhwIjoxODI2NDk1OTk5fQ.eyJpZCI6IjZlZDYwMTZjLWMzNzUtNDAzOS05ZDA5LTZlY2ZhMmQ2ODc0MSIsImRhdGEiOnt9LCJyYW5kb20iOiI2YjE5NTg2MTE2ZDVhNDk2ZWU5ZmM5YTRkNzhhNDAxNCJ9.guNyDrM-_itYRIeenrULt39CtmjfWT5Wvh0hVWxIIiOEAxHLXLcV3fKWp7VXtPNbDTmsaOIpmGqHwaWUr7eB_Q}{HadoopMIF replication package}. The Spark dataset and Hades implementation are available from their original repositories \citep{lee2023sparkdata,hades2023software}.

\section*{Declaration of generative AI and AI-assisted technologies in the manuscript preparation process}
During the preparation of this work, the authors used OpenAI Codex to assist with language editing, manuscript revision, LaTeX formatting, figure preparation, and consistency checks. The authors reviewed and edited the AI-assisted content as needed and take full responsibility for the content of the published article.

\bibliographystyle{assets/plainnat}
\bibliography{refs}
\end{document}